\documentclass[11pt]{article}

\usepackage{acl}

\usepackage{times}
\usepackage{latexsym}
\usepackage{amsmath}
\usepackage{tabularray}
\usepackage{makecell}
\UseTblrLibrary{booktabs}
\usepackage{makecell}
\usepackage{multirow}
\usepackage{booktabs}
\usepackage[T1]{fontenc}

\usepackage[utf8]{inputenc}

\usepackage{microtype}

\usepackage{inconsolata}

\usepackage{graphicx}
\usepackage{xcolor}

\title{Exposure-Aware Generative Creator Ranking}

\author{
  \textbf{Niloufar Naeeni} \quad
  \textbf{Shayan Alipour} \quad
  \textbf{Mehdi Kargar} \quad
  \textbf{Morteza Zihayat} \\
  Toronto Metropolitan University, Toronto, Canada \\
  {\small\texttt{
    \{niloufarnaeeni,shayan.alipour,kargar,mzihayat\}@torontomu.ca
  }}
}
\begin{document}
\maketitle

\begin{abstract}
LLM-based generative rankers can produce ordered creator identifiers from project descriptions, but standard next-token prediction provides little control over how exposure is allocated across creators with different levels of prior visibility. We propose \textsc{REDS}, an exposure-aware distribution shaping framework for generative creator ranking. \textsc{REDS} regularizes the project-local creator distribution using KL-based objectives over visibility-aware group and creator-level exposure targets. Experiments on two creator leaderboards show that \textsc{REDS} improves ranking relevance, shifts exposure toward less visible but relevant creators, and reduces visibility concentration across creator groups and individual creators.
\end{abstract}

\section{Introduction}

Large language models (LLMs) are increasingly being explored as ranking models in retrieval and recommendation systems, where rich textual context can be used to generate ordered outputs over candidate items. Recent work formulates ranking as a generation problem, where the model directly produces a ranked sequence of candidate identifiers conditioned on a query or task description~\citep{sun2023chatgpt,chao2024make,li2024learning}. This generative formulation provides a flexible interface for list-wise ranking, but standard next-token prediction optimizes the likelihood of the next identifier token rather than the quality and allocation properties of the final ranked list. Prior work shows that ranking requires learning which candidates should appear above others, creating a gap between identifier generation and the desired ranking behavior~\citep{chao2024make,li2024learning,rozonoyer2026autoregressive}. Since autoregressive rankers generate identifiers sequentially, early token probabilities can also influence downstream ranking positions and exposure allocation.

These issues are particularly important in creator-centered platforms, where ranking systems mediate visibility, reputation, and access to opportunities. Such platforms increasingly rely on ranking models to match creators with relevant projects, tasks, and audiences. Recommendation feedback loops can amplify popularity bias, while generative search can favor already prominent creators~\citep{mansoury2020feedback,alipour2026attention}. High prior visibility alone is not inherently unfair; the concern arises when exposure differences are not justified by project relevance.\par

Generative ranking introduces an additional challenge in these settings. Because creator identifiers are generated sequentially, prior visibility can bias early token probabilities toward prominent creators despite similar relevance. Next-token prediction alone does not explicitly control this exposure allocation. Prior IR research has investigated exposure allocation by jointly optimizing ranking relevance and fair visibility for content providers~\citep{wu2023multi} and learning ranking scores that align group exposure with targets based on the relevance of items in each group~\citep{chen2023learn}. Recent generative recommendation methods guide token generation with rewards assigned to recommended items~\citep{gao2025flower}, optimize generated lists using ranking quality and group fairness measures~\citep{chen2026blade}, and mitigate popularity bias at both the token and item levels~\citep{lu2026hd}. These advances motivate shaping creator-token probabilities while accounting for both project relevance and historical visibility.\par

To address this problem, we propose \textsc{REDS}\footnote{\url{https://github.com/HCMI-Lab/exposure-aware-generative-creator-ranking}}, a relevance and exposure distribution shaping framework for LLM-based generative creator ranking.
 Rather than treating exposure imbalance as a purely post-hoc ranking issue, \textsc{REDS} shapes the creator distribution during training through exposure-aware distribution regularization.
Building on prior work in distributional alignment and fair ranking~\citep{llm_bias_desired_distribution,chen2023learn}, we apply KL-based objectives to project-local creator-token probabilities at the first generation step.
The group-level objective guides exposure across low-, mid-, and high-attention groups using relevance-aware targets, while the creator-level objective accounts for each creator's relevance and historical attention to discourage exposure concentration among individuals, even when group-level exposure is balanced.
Our contributions are as follows. \textbf{First}, we formulate creator ranking as an \textit{exposure-aware generative ranking problem} in which autoregressive decoding directly influences visibility allocation across creators. \textbf{Second}, we propose \textsc{REDS}, a relevance and exposure distribution shaping framework that regularizes project-local creator distributions beyond standard next-token prediction. \textbf{Third}, we introduce a two-level exposure shaping strategy over attention-based creator groups and individual creators, and evaluate its impact on ranking relevance, exposure allocation, and creator-level concentration.

\section{Proposed Method}
\label{sec:method}
\vspace{-0.1in}
We present \textsc{REDS}, a relevance and exposure distribution shaping framework for generative creator ranking. Given a project prompt $x_p$ and a candidate creator set $C_p$, the model generates an ordered sequence of creator identifiers $y=(y_1,y_2,\ldots,y_T)$, where each $y_t \in C_p$ corresponds to a creator token and earlier positions indicate higher ranks. Each creator $i \in C_p$ is associated with a relevance label $r_i$, derived from the project leaderboard, and a normalized prior visibility score $a_i$, representing the creator's existing level of platform attention.

\textbf{Problem Formulation.} Given a project $p$, the goal of generative creator ranking is to produce an ordered creator list that satisfies three objectives. \textbf{(O1) Relevance preservation.} Creators with higher relevance to the project should appear earlier in the generated ranking. We use $r_i$, derived from the project leaderboard, as the relevance signal. \textbf{(O2) Exposure shaping.}  The generated ranking should avoid disproportionately concentrating exposure on creators with high prior visibility. Instead, exposure should be distributed more appropriately across creators with different levels of prior attention. \textbf{(O3) Creator-level diversity. } Exposure should not collapse onto only a few individual creators, even when group-level exposure is balanced.

These objectives are particularly important in autoregressive ranking as generation probabilities directly influence ranking exposure. Earlier generated creator identifiers receive higher visibility, making the underlying generation distribution an implicit exposure allocation mechanism. To model this behavior, we define a project-local generative exposure distribution over the candidate creators of each project.

\textbf{Exposure-Aware Generative Ranking. }
Given a project $p$, let $s_i$ denote the model score assigned to creator $i \in C_p$ at the first generation step. We define the project-local generative exposure distribution as:

\begin{equation}
\label{eq:project-local-prob}
p_i =\frac{\exp(s_i)} {\sum_{j \in C_p}\exp(s_j)}, \quad i \in C_p. 
\end{equation}

Unlike standard language-model decoding over the full vocabulary, the distribution is computed only over creators within the current project candidate set $C_p$. We interpret $p_i$ as the exposure probability induced by autoregressive generation, where creators with larger probability mass are more likely to appear in earlier ranking positions and therefore receive greater visibility.

To satisfy objectives O1--O3, \textsc{REDS} shapes this project-local exposure distribution during training using exposure-aware regularization objectives at both the group and creator levels.

\textbf{Group-Level Exposure Shaping. } To satisfy O2, we organize creators within each project into three visibility groups:$ \mathcal{G}=\{\text{low},\text{mid},\text{high}\}$, 
constructed according to creators' prior visibility scores. These groups allow the model to explicitly control how exposure is distributed across creators with different levels of existing attention. Let $GM_{g,i}\in\{0,1\}$ indicate whether creator $i$ belongs to visibility group $g$. The predicted exposure allocated to group $g$ is:
\vspace{-0.1in}

\begin{equation}
\label{eq:pred-group-exposure}
\epsilon_{\mathrm{pred}}(g)=\sum_{i \in C_p} p_i GM_{g,i}. 
\end{equation}
Given a target exposure distribution $\epsilon(g)$, we define the group-level exposure shaping loss using KL divergence:
\vspace{-0.1in}

\begin{equation}
\label{eq:group-kl}
L_{\mathrm{group}}(\epsilon)=\sum_{g \in \mathcal{G}}\epsilon(g)\log\frac{\epsilon(g)}{\epsilon_{\mathrm{pred}}(g)
}.
\end{equation}

This objective aligns the model-induced exposure distribution with the desired exposure allocation across visibility groups.

\textit{Relevance-balanced target.}
We first define a conservative exposure target that preserves ranking relevance while softly encouraging more balanced visibility allocation. The relevance-based group distribution is:
\begin{equation}
\label{eq:rel-group}
\epsilon_{\mathrm{rel}}(g)=
\frac{
\sum_{i \in C_p} r_i GM_{g,i}
}{
\sum_{i \in C_p} r_i
}.
\end{equation}
We then interpolate this relevance distribution with a uniform distribution over visibility groups:
\begin{equation}
\label{eq:fair-target}
\epsilon_{\mathrm{fair}}(g)
=
(1-\alpha)\epsilon_{\mathrm{rel}}(g)
+
\alpha \frac{1}{|\mathcal{G}|},
\end{equation}
where $\alpha$ controls the strength of exposure balancing. In our experiments, $|\mathcal{G}|=3$.

\textit{High-visibility suppressed target.}
While the relevance-balanced target encourages softer exposure equalization, it does not explicitly suppress dominant visibility groups. To more directly reduce concentration on highly visible creators, we define a suppressed target distribution. Starting from $\epsilon_{\mathrm{rel}}(g)$, we reduce the high-visibility exposure mass by margin 
$\delta$:
$\tilde{\epsilon}(\text{high})=\max\left(
\epsilon_{\mathrm{rel}}(\text{high})-\delta,0
\right).$ Let 
\begin{equation}
\Delta =
\epsilon_{\mathrm{rel}}(\text{high})-\tilde{\epsilon}(\text{high})
\end{equation}
denote the actual removed mass. We redistribute this mass uniformly over the non-high visibility groups:
\begin{equation}
\label{eq:supp-low-mid}
\tilde{\epsilon}(g)
=
\epsilon_{\mathrm{rel}}(g)
+
\frac{\Delta}{|\mathcal{G}|-1},
\quad
g \in \mathcal{G}\setminus\{\text{high}\}.
\end{equation}
The final normalized target is:
\begin{equation}
\label{eq:supp-target}
\epsilon_{\mathrm{supp}}(g)
=
\frac{\tilde{\epsilon}(g)}
{\sum_{g' \in \mathcal{G}}\tilde{\epsilon}(g')}.
\end{equation}

This preserves relevance-aware exposure allocation while explicitly discouraging excessive visibility concentration on highly exposed creators.

\textbf{Creator-Level Exposure Shaping. }Group-level exposure control alone may still concentrate exposure on only a few creators within each visibility group. To satisfy O3, we therefore introduce creator-level exposure shaping.

We define a creator-level target distribution:

\begin{equation}
\label{eq:creator-target}q_i=\frac{r_i \exp(-a_i)}{
\sum_{j \in C_p} r_j \exp(-a_j)}.
\end{equation}

The creator-level shaping loss is:

\begin{equation}
\label{eq:creator-kl}
L_{\mathrm{creator}}=\sum_{i \in C_p}q_i\log\frac{q_i}{p_i}.
\end{equation}

Here, $r_i$ preserves relevance-aware ranking behavior, while $\exp(-a_i)$ discounts creators with larger prior visibility scores. This objective encourages broader exposure allocation across individual creators rather than repeatedly concentrating probability mass on only a small subset of already prominent creators.

\textbf{Unified Training Objective. } The generative ranker is trained by jointly optimizing relevance preservation and exposure-aware distribution shaping objectives. We instantiate \textsc{REDS} using three objective variants. \textsc{i) FairGroup} applies group-level exposure shaping using the relevance-balanced target $\epsilon_{\mathrm{fair}}$. \textsc{ii)SuppGroup} applies group-level exposure shaping using the high-visibility suppressed target $\epsilon_{\mathrm{supp}}$. \textsc{iii)SuppGroup+Creator} further incorporates creator-level exposure shaping. The unified training objective is:
\vspace{-0.1in}
\begin{equation}
\label{eq:final-objective-general}
L=
L_{\mathrm{NTP}}+
\lambda_g L_{\mathrm{group}}(\epsilon)+
\lambda_c L_{\mathrm{creator}},
\end{equation}

where $L_{\mathrm{NTP}}$ is the autoregressive next-token prediction objective, $L_{\mathrm{group}}$ is the group-level exposure shaping loss, and $L_{\mathrm{creator}}$ is the creator-level shaping loss. The target distribution $\epsilon$ is instantiated as $\epsilon_{\mathrm{fair}}$ for \textsc{FairGroup} and as $\epsilon_{\mathrm{supp}}$ for \textsc{SuppGroup} and \textsc{SuppGroup+Creator}.

\vspace{-0.1in}
\section{Experiments}

\begin{table*}[t]
\centering

\begingroup
\footnotesize
\setlength{\tabcolsep}{1.35pt}
\renewcommand{\arraystretch}{0.99}
\begin{tabular*}{\textwidth}{@{\extracolsep{\fill}}lll*{10}{r}@{}}
\toprule
\multirow{2}{*}{\textbf{Dataset}} &
\multirow{2}{*}{\textbf{Model}} &
\multirow{2}{*}{\textbf{Method}} &
\multicolumn{1}{c}{\textbf{Relevance}} &
\multicolumn{6}{c}{\textbf{Group exposure and prior attention}} &
\multicolumn{3}{c}{\textbf{Concentration}} \\
\cmidrule(lr){4-4}
\cmidrule(lr){5-10}
\cmidrule(l){11-13}
& & &
\makecell{NDCG\\@10 $\uparrow$} &
\makecell{Low\\Exp. $\uparrow$} &
\makecell{Mid\\Exp.} &
\makecell{High\\Exp. $\downarrow$} &
\makecell{Gap\\@10} &
\makecell{Avg.\\Att. $\downarrow$} &
\makecell{Disc.\\Att. $\downarrow$} &
\makecell{Low\\Gini $\downarrow$} &
\makecell{Mid\\Gini $\downarrow$} &
\makecell{High\\Gini $\downarrow$} \\
\midrule

\multirow[t]{15}{*}{\textbf{Kaito}}
& \multirow{5}{*}{Llama 1B}
& NTP & 0.3283 & 0.2637 & 0.2882 & 0.4480 & 0.6800 & 7.0670 & 8.8775 & 0.8605 & 0.8333 & 0.8482 \\

& & LTRGR
& 0.3940 & 0.2059 & 0.3210 & 0.4731 & 0.6303 & 7.4653 & 9.0658 & 0.7746 & \textbf{0.5228} & 0.7790 \\

& & FairGroup
& 0.3716 & 0.3363 & 0.3824 & 0.2814 & 0.4705 & 7.0402 & 8.8021 & 0.7809 & 0.8205 & 0.7773 \\

& & SuppGroup
& 0.4082 & 0.3118 & 0.4765 & \textbf{0.2118} & 0.5236 & 7.0549 & 8.7185 & 0.7870 & 0.8251 & 0.7165 \\

& & SuppGroup+Creator
& \textbf{0.4199} & \textbf{0.4294} & 0.3235 & 0.2471 & 0.5583 & \textbf{7.0058} & \textbf{8.5605} & \textbf{0.7504} & 0.7409 & \textbf{0.6627} \\

\cmidrule(lr){2-13}

& \multirow{5}{*}{Llama 3B}
& NTP & 0.3278 & 0.2823 & 0.3205 & 0.3970 & 0.6492 & 7.2655 & 8.8453 & 0.8320 & 0.7803 & 0.8163 \\

& & LTRGR
& \textbf{0.3577} & 0.2040 & 0.3184 & 0.4776 & 0.4028 & 7.8111 & 9.4934 & \textbf{0.6251} & 0.8527 & 0.7771 \\

& & FairGroup
& 0.3348 & 0.4000 & 0.3176 & 0.2824 & 0.4342 & 6.9530 & 8.6731 & 0.8549 & 0.7806 & 0.7850 \\

& & SuppGroup
& 0.3425 & 0.4529 & 0.2971 & 0.2500 & 0.6198 & 6.8322 & 8.5736 & 0.8479 & \textbf{0.6690} & 0.6783 \\

& & SuppGroup+Creator
& 0.3559 & \textbf{0.4980} & 0.3255 & \textbf{0.1765} & 0.5496 & \textbf{6.3287} & \textbf{8.2391} & 0.7898 & 0.6862 & \textbf{0.5378} \\

\cmidrule(lr){2-13}

& \multirow{5}{*}{Llama 8B}
& NTP & 0.3659 & 0.2716 & 0.2833 & 0.4451 & 0.8582 & 7.3554 & 9.0076 & 0.7862 & 0.7375 & 0.7990 \\

& & LTRGR
& 0.3807 & 0.2104 & 0.2646 & 0.5250 & 0.4607 & 7.6016 & 9.3476 & \textbf{0.4702} & 0.7958 & 0.8295 \\

& & FairGroup
& 0.3951 & 0.3673 & 0.3595 & 0.2732 & 0.4057 & 7.3588 & 9.0370 & 0.7585 & 0.8114 & 0.7990 \\

& & SuppGroup
& 0.3845 & 0.3471 & 0.3824 & \textbf{0.2706} & 0.5384 & 6.9775 & 8.7406 & 0.7395 & 0.8082 & 0.6503 \\

& & SuppGroup+Creator
& \textbf{0.4000} & \textbf{0.3806} & 0.3372 & 0.2822 & 0.6298 & \textbf{6.0358} & \textbf{7.4701} & 0.6475 & \textbf{0.5920} & \textbf{0.5829} \\

\midrule

\multirow[t]{15}{*}{\textbf{GiveRep}}
& \multirow{5}{*}{Llama 1B}
& NTP & 0.6210 & 0.3819 & 0.3571 & 0.2610 & 0.5830 & 3.8230 & 5.5834 & 0.4858 & 0.4604 & 0.4110 \\

& & LTRGR
& 0.6502 & 0.3504 & 0.3750 & 0.2746 & 0.5594 & 3.9394 & 5.6478 & 0.4588 & \textbf{0.3592} & 0.3924 \\

& & FairGroup
& 0.6586 & 0.3903 & 0.3471 & 0.2625 & 0.4584 & 3.7626 & 5.4300 & 0.4516 & 0.4431 & 0.4109 \\

& & SuppGroup
& 0.6628 & \textbf{0.3965} & 0.3578 & \textbf{0.2457} & 0.4652 & 3.7301 & 5.4142 & 0.4536 & 0.4541 & 0.3997 \\

& & SuppGroup+Creator
& \textbf{0.6699} & 0.3934 & 0.3517 & 0.2548 & 0.4320 & \textbf{3.7215} & \textbf{5.3899} & \textbf{0.4419} & 0.4372 & \textbf{0.3837} \\

\cmidrule(lr){2-13}

& \multirow{5}{*}{Llama 3B}
& NTP & 0.6586 & 0.3973 & 0.3382 & 0.2645 & 0.4566 & 3.8713 & 5.6488 & 0.4670 & 0.4433 & 0.3933 \\

& & LTRGR
& \textbf{0.6719} & 0.3546 & 0.3371 & 0.3084 & 0.3542 & 4.0278 & 5.8716 & \textbf{0.4004} & 0.4654 & \textbf{0.3829} \\

& & FairGroup
& 0.6566 & 0.3992 & 0.3425 & 0.2583 & 0.4609 & \textbf{3.7285} & \textbf{5.2713} & 0.4483 & 0.4396 & 0.3835 \\

& & SuppGroup
& 0.6621 & 0.3981 & 0.3514 & \textbf{0.2506} & 0.4510 & 3.7436 & 5.4121 & 0.4627 & 0.4454 & 0.4138 \\

& & SuppGroup+Creator
& 0.6686 & \textbf{0.4035} & 0.3398 & 0.2568 & 0.4519 & 3.7432 & 5.2817 & 0.4550 & \textbf{0.4354} & 0.3925 \\

\cmidrule(lr){2-13}

& \multirow{5}{*}{Llama 8B}
& NTP & 0.6372 & 0.3869 & 0.3544 & 0.2587 & 0.5945 & 3.7493 & 5.4173 & 0.4625 & 0.4289 & 0.4050 \\

& & LTRGR
& 0.6438 & 0.3535 & 0.3442 & 0.3023 & 0.4283 & 3.8173 & 5.5281 & \textbf{0.3520} & 0.4471 & 0.4134 \\

& & FairGroup
& 0.6628 & 0.3981 & 0.3506 & 0.2514 & 0.4264 & 3.7289 & 5.4116 & 0.4570 & 0.4405 & 0.3896 \\

& & SuppGroup
& 0.6587 & 0.4004 & 0.3429 & 0.2568 & 0.4459 & 3.7351 & 5.3949 & 0.4558 & 0.4532 & 0.3941 \\

& & SuppGroup+Creator
& \textbf{0.6901} & \textbf{0.4116} & 0.3417 & \textbf{0.2467} & 0.4869 & \textbf{3.7034} & \textbf{5.3524} & 0.4692 & \textbf{0.4219} & \textbf{0.3841} \\

\bottomrule
\end{tabular*}
\endgroup

\vspace{1pt}

\parbox{\textwidth}{\footnotesize
Bold indicates the best value within each dataset--model
block for metrics with a specified preferred direction.
}
\caption{Ranking relevance and exposure on Kaito and GiveRep at $k=10$.}
\label{tab:llama_fairness_results}\label{tab:main_comparison}
\end{table*}

\vspace{-0.1in}

\textbf{Experimental Setup and Evaluation. }

\begin{figure}[t]
    \centering
    \includegraphics[
        width=\linewidth
    ]{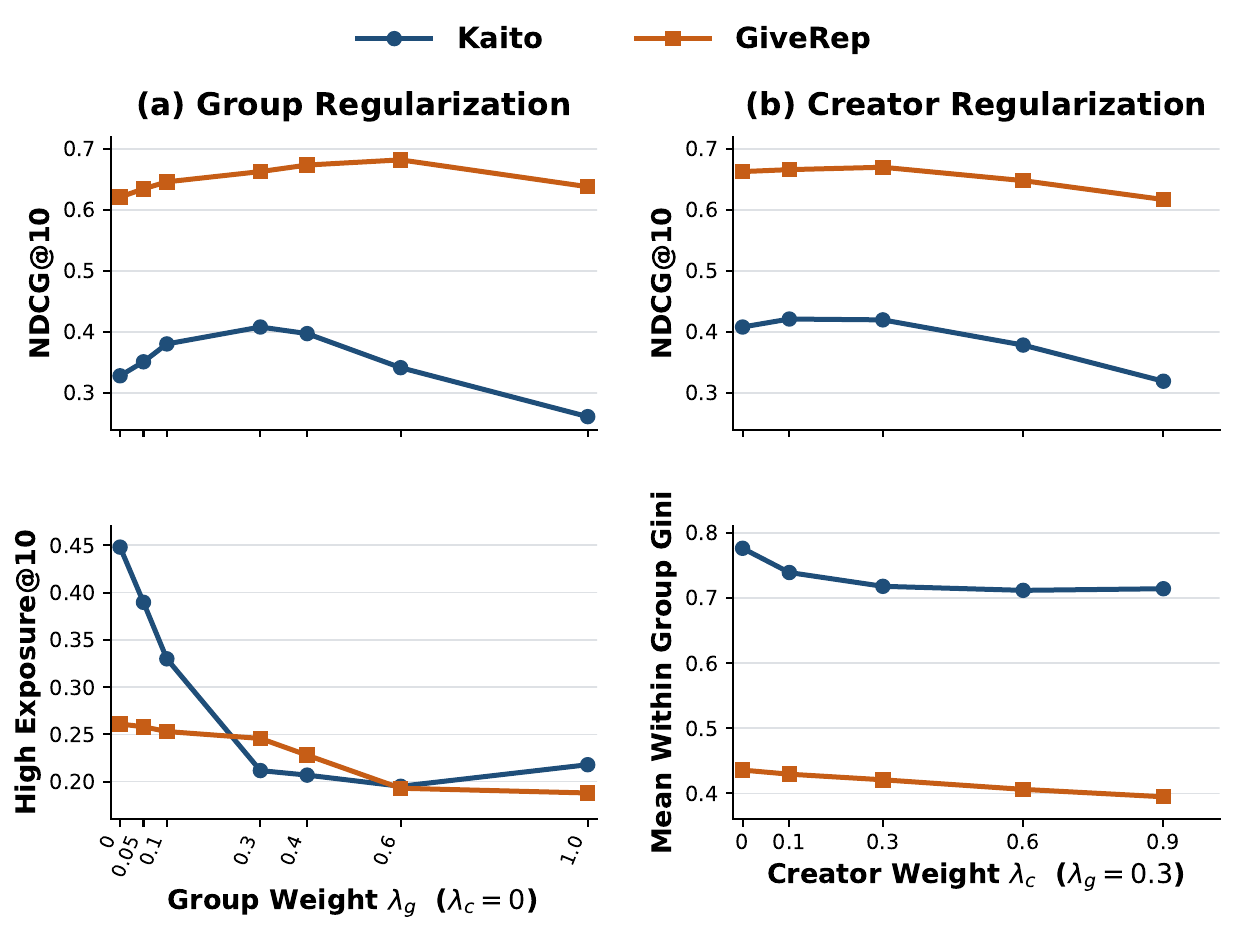}
    \caption{
        Sensitivity of REDS to group and creator
        regularization on Kaito and GiveRep.
        (a) NDCG@10 and high-group exposure under
        varying $\lambda_g$ ($\lambda_c=0$).
        (b) NDCG@10 and mean within-group Gini under
        varying $\lambda_c$ ($\lambda_g=0.3$).
    }
    \label{fig:reds_sensitivity}
\end{figure}

We construct two generative creator-ranking benchmarks using
project leaderboards from the Web3 platforms
Kaito\footnote{\url{https://yaps.kaito.ai}} (7,991 examples)
and GiveRep\footnote{\url{https://giverep.com/}} (5,680 examples).
Both platforms rank creators based on project-relevant activity
and engagement on social platforms such as X and provide
attention scores that we use as measures of prior visibility.
 Since the original data does not contain standardized skill requirements, we use an LLM-based annotation pipeline to infer reusable Web3 skill descriptions and incorporate them into project prompts. Creators are grouped into low-, mid-, and high-visibility buckets according to their attention scores, and projects are split into 85/5/10 train/validation/test sets. We compare the three \textsc{REDS} variants with standard next-token prediction (\textsc{NTP}) and an adapted Learning to Rank in Generative Retrieval (LTRGR) baseline~\citep{li2024learning}, which
adds pairwise ranking supervision without exposure-aware regularization. We evaluate models using ranking, exposure, and concentration metrics. Ranking quality is measured using graded NDCG@10. Exposure behavior is evaluated using group exposure shares (Low Exp., Mid Exp., High Exp.), exposure gap (Gap@10), and average/discounted visibility scores (Avg Att., Disc Att.). To measure creator-level concentration, we report within-group Gini coefficients (Low Gini, Mid Gini, High Gini). Full metric definitions are provided in Appendix~\ref{app:metrics}. Experiments use LoRA or QLoRA depending on model size and are run on an NVIDIA RTX 6000 Ada GPU. Training settings are provided in Appendix~\ref{app:training_settings}, with regularization sensitivity examined in Figure~\ref{fig:reds_sensitivity}.

\textbf{Findings.} 

Table~\ref{tab:llama_fairness_results} compares
\textsc{NTP}, LTRGR, and the three \textsc{REDS}
variants across three Llama models on Kaito and GiveRep.
 We report ranking relevance, exposure allocation, visibility concentration, and creator-level concentration metrics. %
\vspace{-0.05in}
\paragraph{1) Exposure-aware objectives improve ranking relevance.}
Across both Kaito and GiveRep, the proposed objectives generally
improve ranking relevance compared with standard next-token
prediction (\textsc{NTP}). In particular, \textsc{SuppGroup+Creator}
improves NDCG@10 over \textsc{NTP} across all three Llama models on
both datasets. On Kaito, the largest improvement is observed for
Llama 1B, increasing NDCG@10 from 0.3283 to 0.4199. On GiveRep,
Llama 8B improves from 0.6372 to 0.6901. The relevance-focused
LTRGR baseline also improves NDCG@10 over \textsc{NTP}, showing
the benefit of explicit ranking supervision. Overall, these
results indicate that exposure-aware regularization can improve
ranking relevance while guiding exposure allocation. Similar
relevance improvements over \textsc{NTP} are observed across
DeepSeek and Qwen models in the Kaito appendix results.

\paragraph{2) Group-level shaping redistributes visibility away from highly exposed creators.}
Across both datasets, the exposure-aware objectives generally
shift visibility toward lower-attention creators compared with
\textsc{NTP} and LTRGR. In particular, \textsc{SuppGroup+Creator}
increases Low Exp. and reduces High Exp. relative to both
baselines across all three Llama models on Kaito and GiveRep.
\textsc{FairGroup} encourages exposure alignment through a
relevance-balanced target, while \textsc{SuppGroup} more directly
reduces exposure allocated to highly visible creators. On Kaito,
\textsc{FairGroup} achieves the lowest Gap@10 among the REDS
variants across all three models. Since Gap@10 measures
alignment with the specified exposure target, it should not
be interpreted as a common fairness score across different
targets. 

\paragraph{3) Creator-level shaping achieves the strongest relevance--visibility trade-off.}
Across both datasets, \textsc{SuppGroup+Creator} combines
improvements in ranking relevance with reduced historical
attention among ranked creators. Compared with both \textsc{NTP}
and LTRGR, it consistently reduces Avg Att. and Disc Att.
across the three Llama models. It also reduces High Gini
relative to \textsc{NTP} across all six dataset--model settings,
indicating a more even distribution of exposure
within the high-attention group. The remaining within-group Gini measures vary across
methods, showing that group-level exposure allocation and
individual creator concentration capture different aspects
of ranking behavior. These results suggest that creator-level shaping complements
group-level objectives by accounting for individual relevance
and historical attention.
\paragraph{4) Sensitivity to exposure regularization strengths.}
Figure~\ref{fig:reds_sensitivity} examines how the group-level
and creator-level regularization weights affect ranking relevance
and exposure allocation on Kaito and GiveRep.
Increasing group regularization generally reduces high-group
exposure, while ranking relevance is strongest at intermediate
weights. Similarly, increasing creator regularization reduces
within-group concentration, with moderate weights maintaining
stronger ranking relevance.

Overall, the results on Kaito and GiveRep suggest that
exposure-aware distribution shaping can improve ranking
relevance while reducing visibility concentration across
creator groups and individual creators. The comparison
with LTRGR further distinguishes relevance-focused
ranking supervision from the additional exposure control
provided by REDS.

\section{Conclusion}
\label{sec:conclusion}

We introduced \textsc{REDS}, an exposure-aware framework for generative creator ranking that shapes the project-local creator distribution during autoregressive ranking. Experiments on Kaito and GiveRep creator
leaderboards show that exposure-aware training objectives
improve ranking relevance while reducing visibility concentration
across creator groups and individual creators. Overall, the results demonstrate that LLM-based generative rankers can be made more exposure-aware through training-time distribution shaping.
\vspace{-0.1in}
\section*{Limitations}
\vspace{-0.1in}
Our evaluation on Kaito and GiveRep demonstrates consistent
relevance and exposure improvements across two independent
Web3 creator platforms. Future work will extend this
evaluation to other creator ecosystems as datasets
containing both project-specific relevance and historical
visibility signals become available.
Additionally, REDS currently uses static prior visibility
signals and predefined visibility groups. Future work will
explore dynamic visibility information and adaptive
exposure targets to support changing creator ecosystems.

\bibliography{custom}

\appendix
\section{Appendix}
\label{sec:appendix}
\begin{figure}[!htbp]
    \centering
    \includegraphics[width=\columnwidth]{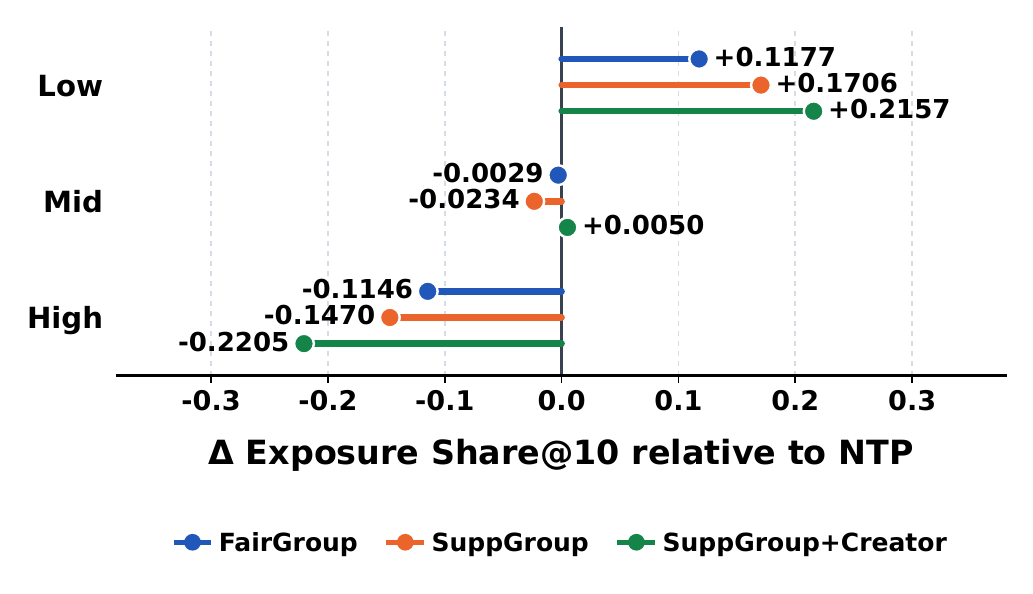}
    \caption{Group exposure share changes relative to \textsc{NTP} at $k=10$ on Kaito using Llama-3.2-3B. Positive and negative values indicate increased and decreased group representation, respectively.}
    \label{fig:exposure_shift}
\end{figure}

\begin{figure}[!htbp]
    \centering
    \includegraphics[width=\columnwidth]{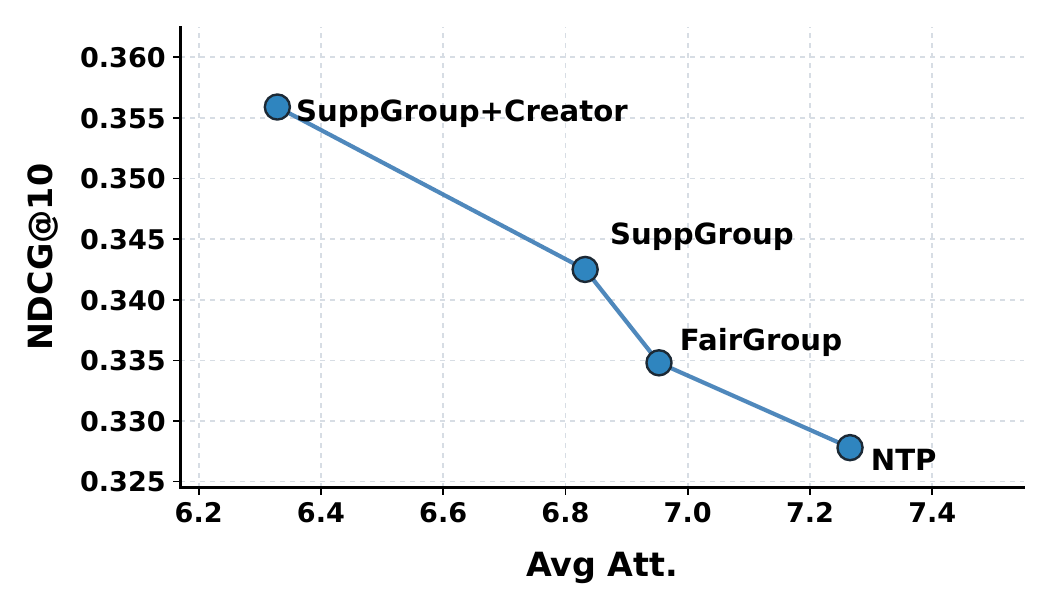}
    \caption{Ranking relevance versus average historical attention on Kaito using Llama-3.2-3B. Higher NDCG@10 and lower Avg Att. are preferred. Connecting lines are visual guides between the evaluated methods.}
    \label{fig:exposure_tradeoff}
\end{figure}

\paragraph{Additional Exposure Analysis.}
Figures~\ref{fig:exposure_shift} and~\ref{fig:exposure_tradeoff}
provide further insights into the exposure behavior of
\textsc{REDS} on Kaito using Llama-3.2-3B.
Figure~\ref{fig:exposure_shift} shows how the proposed
objectives redistribute exposure across visibility groups
relative to \textsc{NTP}, while
Figure~\ref{fig:exposure_tradeoff} illustrates how
improvements in ranking relevance are accompanied by
reductions in historical attention among ranked creators.

\subsection{Dataset Construction Details}
\label{app:dataset_details}

This appendix details the construction of the Kaito
and GiveRep generative creator-ranking benchmarks.

\subsubsection{Skill Annotation}
\label{app:skill_annotation}

The original project data does not contain standardized skill requirements. We therefore use GPT-5 to infer project-level skill descriptions from available project information. The goal is to create a compact shared vocabulary of reusable Web3 skills, rather than generating independent free-form skills for each project.

The annotation is guided by broad Web3 categories and constrained to blockchain-specific concepts. GPT-5 produces a shared skill vocabulary together with project--skill assignments, while merging synonyms, avoiding project-specific names, and excluding generic non-Web3 terms. We validate that each assignment references a valid skill identifier before inserting the corresponding skill descriptions into the ranking prompts.

\subsubsection{Project-Description Variants}
\label{app:project_description_variants}

To increase training diversity, we create multiple rewritten versions of each project description before constructing the ranking examples. These variants describe the same project from complementary perspectives, emphasizing suitable contributor roles, required skills, technical mechanisms, and concise project summaries. All variants preserve the original project meaning and are paired with the same project-level creator leaderboard.

\subsubsection{Prompt Construction}
\label{app:prompt_construction}

Each training example is constructed from a project prompt and a target creator sequence. The prompt contains a project-description variant and inferred skill descriptions. The output is a sequence of creator identifiers, ordered according to the target leaderboard segment. The model is instructed not to repeat creator identifiers and not to generate explanations.

We use three prompt families. The first prompt asks the model to generate the highest-ranked creators from the beginning of the leaderboard. The second prompt is a paraphrased relevance-oriented version of the same top-$k$ task. The third prompt asks the model to generate creators from a specific rank interval. These prompt variants increase instruction diversity while preserving the same underlying ranking supervision.

\paragraph{Representative prompt template.}

\begin{quote}
\small
Task: Generate relevant creators for the project.

Project description: \{project\_description\}

Required skills:

\{skill\_descriptions\}

Return the requested creator IDs for this project in the correct ranking order.

Do not repeat any creator.

Do not output explanations.
\end{quote}

For top-ranked examples, the requested IDs correspond to the beginning of the leaderboard, such as ranks 1--5, 1--10, or 1--20. For rank-range examples, the requested IDs correspond to later intervals, such as ranks 11--20 or 21--30.

\subsubsection{Relevance Labels}
\label{app:relevance_labels}

We use the Kaito and GiveRep leaderboards as relevance supervision. For each project, ranked creators are sorted by leaderboard position and converted into dense ranks when needed. For a project with $n$ ranked creators, the creator at dense rank $r$ receives the graded relevance label
\begin{equation}
    y_i = \frac{n-r+1}{n}.
\end{equation}
\subsubsection{Relevance and Prior Attention}

We examine the relationship between project relevance
and historical attention on Kaito and GiveRep.
Table~\ref{tab:relevance_attention} reports the
rank--attention correlation and pairwise ordering
mismatch for both datasets.
The modest correlations and observed ordering
disagreements indicate that project relevance and
prior attention are related but not interchangeable,
motivating exposure-aware ranking.

\begin{table}[t]
\centering
\small
\setlength{\tabcolsep}{5pt}
\begin{tabular}{lcc}
\toprule
\textbf{Metric} & \textbf{Kaito} & \textbf{GiveRep} \\
\midrule
Rank--attention corr. & $-0.242$ & $-0.345$ \\
Pairwise mismatch & 41.6\% & 39.9\% \\
\bottomrule
\end{tabular}
\caption{Relationship between project relevance
and historical attention on Kaito and GiveRep.}
\label{tab:relevance_attention}
\end{table}

\subsubsection{Creator Tokens and First-Step Scoring}
\label{app:creator_token_scoring}

Creator identifiers are added to the tokenizer as special tokens, so each creator ID is treated as a single output token. We compute exposure-aware shaping from the creator-token logits at the first creator-generation step, which provides a listwise distribution over all project candidates before any creator has been decoded. We use this distribution because later-step logits are conditioned on previously generated identifiers, while the first-step logits compare all candidates under the same project context. Since early ranks receive the largest visibility, shaping this initial distribution directly targets the highest-exposure part of the generated ranking.

\subsubsection{Training and Hyperparameter Settings}
\label{app:training_settings}

We fine-tune all models using parameter-efficient adaptation, with LoRA for models below 7B parameters and QLoRA for larger models. All experiments are conducted on a single NVIDIA RTX 6000 Ada GPU with 48GB of GPU memory.

For both Kaito and GiveRep, the main experiments use
$\lambda_g=\lambda_c=0.3$.
Figure~\ref{fig:reds_sensitivity} examines the
sensitivity of ranking relevance and exposure to
these regularization weights.

\subsection{Evaluation Metrics}
\label{app:metrics}

We evaluate each method using ranking effectiveness, exposure fairness, creator-level concentration, and skill coverage metrics. All metrics are computed at cutoff $k$, with the main results reported at $k=10$.

\paragraph{Ranking effectiveness.}
We report graded NDCG@k to evaluate whether highly relevant creators are ranked near the top. Let $rel_i$ denote the graded relevance gain of the creator ranked at position $i$. We compute:
\begin{equation}
\mathrm{DCG@}k
=
\sum_{i=1}^{k}
\frac{rel_i}{\log_2(i+1)} ,
\end{equation}
and normalize it by the ideal ranking:
\begin{equation}
\mathrm{NDCG@}k
=
\frac{\mathrm{DCG@}k}{\mathrm{IDCG@}k}.
\end{equation}

Unlike binary relevance metrics, graded NDCG accounts for different levels of creator relevance and gives greater importance to highly relevant creators appearing near the top. Higher values indicate better ranking quality.

\paragraph{Exposure fairness.}
Let $\pi_k(p)$ denote the top-$k$ ranked creators for project $p$, and let
$G(c)\in\{\mathrm{low},\mathrm{mid},\mathrm{high}\}$ denote the attention group
of creator $c$. We report Low Exp., Mid Exp., and High Exp. as the share of
top-$k$ creators assigned to each group:
\begin{equation}
\mathrm{ExpShare}_g@k(p)
=
\frac{1}{k}
\sum_{i=1}^{k}
\mathbf{1}\!\left[G(\pi_k(p)_i)=g\right].
\end{equation}

These shares measure group representation among selected creators without considering their ranking positions.

The group exposure gap, reported as Gap@10, measures how closely the ranking's position-discounted group exposure matches a target distribution. Unlike group exposure shares, this metric gives greater weight to creators appearing at higher ranks.

We first define the discounted exposure assigned to
group $g$ as:
\begin{equation}
E_g^k(p)
=
\frac{
\sum_{i=1}^{k}
\mathbf{1}\!\left[G(\pi_k(p)_i)=g\right]/\log_2(i+1)
}{
\sum_{i=1}^{k}1/\log_2(i+1)
}.
\end{equation}
Then, the exposure gap is:
\begin{equation}
\begin{split}
&\mathrm{Gap@}k(p) \\
&= \sum_{g\in\{\mathrm{low},\mathrm{mid},\mathrm{high}\}}
\left|
E_g^k(p)-\epsilon_{\mathrm{target}}(g)
\right|.
\end{split}
\end{equation}
Here, $\epsilon_{\mathrm{target}}$ is instantiated according to the objective
variant, such as $\epsilon_{\mathrm{fair}}$ for \textsc{FairGroup} and
$\epsilon_{\mathrm{supp}}$ for \textsc{SuppGroup} and \textsc{SuppGroup+Creator}.

Lower Gap@$k$ values indicate closer alignment with the specified target. Since different objectives may use different targets, this metric does not necessarily measure fairness against a common distribution.

\paragraph{Attention score metrics.}
Let $a(c)$ be the creator-level attention signal. We apply a monotonic
transformation to stabilize heavy-tailed attention values, using
$g(x)=\log(1+x)$. We report Avg Att. and Disc Att. as:
\begin{equation}
\mathrm{AvgAtt@}k(p)
=
g\!\left(
\frac{1}{k}
\sum_{i=1}^{k}
a(\pi_k(p)_i)
\right),
\end{equation}
\begin{equation}
\mathrm{DiscAtt@}k(p)
=
g\!\left(
\sum_{i=1}^{k}
\frac{
a(\pi_k(p)_i)
}{
\log_2(i+1)
}
\right).
\end{equation}

Avg Att. measures the average historical attention of selected creators, while Disc Att. gives greater weight to creators appearing at higher ranks. Lower values indicate lower historical attention among ranked creators, but do not necessarily imply greater fairness.

\paragraph{Creator-level concentration.}
To measure whether exposure is concentrated on only a few creators within each
attention group, we report within-group Gini coefficients. For each group $g$,
we form the exposure vector $\mathbf{x}_g$ over creators in that group, where
selected creators receive rank-discounted exposure and unselected creators
receive zero exposure. The within-group Gini is:
\begin{equation}
\mathrm{Gini}_g
=
\frac{
\sum_{i=1}^{n_g}
\sum_{j=1}^{n_g}
|x_i-x_j|
}{
2n_g\sum_{i=1}^{n_g}x_i
},
\end{equation}
where $n_g$ is the number of creators in group $g$. We report Low Gini, Mid Gini,
and High Gini. Lower values indicate that exposure is more evenly distributed
within the group.

Balanced exposure across groups does not necessarily imply balanced exposure among individual creators. When a group receives no exposure, its Gini coefficient is undefined; such cases are excluded when averaging Gini values.

\paragraph{Skill coverage.}
We also report SkillCov@k to measure how well the selected creators cover the
skills required by a project. Let $S_q(p)$ be the set of required skills for
project $p$, and let $S_c$ be the skill set of creator $c$. Skill coverage is
defined as:
\begin{equation}
\mathrm{SkillCov@}k(p)
=
\frac{
\left|
S_q(p)\cap
\bigcup_{c\in \pi_k(p)} S_c
\right|
}{
|S_q(p)|
}.
\end{equation}

This metric measures the fraction of required project skills covered by at least one creator in the top-$k$ ranking. Higher values indicate better coverage of the project's required skills.
\subsection{Additional Experimental Results}
\label{app:additional_results}

Table~\ref{tab:model_fairness_results} presents additional
results across model families on Kaito.
\textsc{SuppGroup+Creator} consistently improves
NDCG@10 over \textsc{NTP} while reducing average
attention, discounted attention, and high-group
exposure concentration.

\newcommand{\smallmethod}[1]{{\fontsize{6.5}{6.5}\selectfont #1}}

\begin{table*}[t]
\centering
\scriptsize

\begin{tblr}{
  colspec={l Q[l,wd=1.25cm] c|cccccc|ccc},
  colsep=1pt,
  rowsep=1pt,
  row{1-2}={c},
  cell{1}{1}={r=2}{c},
  cell{1}{2}={r=2}{c},
  cell{1}{4}={c=6}{c},
  cell{1}{10}={c=3}{c},
  cell{3}{1}={r=4}{c},
  cell{7}{1}={r=4}{c},
  cell{11}{1}={r=4}{c},
  vline{4,10}={1-14}{},
  hline{1,15}={0.08em},
  hline{2}={3-12}{},
  hline{3,7,11}={0.05em},
}
Model & Method & Relevance
& Exposure Fairness &&&&&
& Creator-Level Concentration && \\

& & NDCG@10 ↑
& Low Exp. ↑
& Mid Exp. ↑
& High Exp. ↓
& Gap@10 ↓
& Avg Att. ↓
& Disc Att. ↓
& Low Gini ↓
& Mid Gini ↓
& High Gini ↓ \\

\makecell{DeepSeek-R1-Distill\\Qwen-1.5B}
& \smallmethod{NTP}
& 0.3764
& 0.2516
& 0.2323
& 0.5160
& 0.6928
& 7.4749
& 9.1836
& 0.6091
& 0.9032
& 0.7601 \\

& \smallmethod{FairGroup}
& 0.3901
& 0.2294
& 0.3314
& 0.4392
& \textbf{0.5444}
& 7.2674
& 9.0781
& 0.6864
& 0.8352
& 0.6879 \\

& \smallmethod{SuppGroup}
& 0.3678
& 0.2515
& \textbf{0.3735}
& 0.3750
& 0.6981
& 7.1627
& 8.8741
& 0.6845
& 0.8237
& 0.7067 \\

& \smallmethod{\makecell[l]{SuppGroup\\+Creator}}
& \textbf{0.4030}
& \textbf{0.2802}
& 0.3480
& \textbf{0.3719}
& 0.6794
& \textbf{6.0386}
& \textbf{7.6064}
& \textbf{0.4923}
& \textbf{0.6652}
& \textbf{0.6764} \\

\makecell{Qwen2.5-7B\\Instruct}
& \smallmethod{NTP}
& 0.2490
& 0.3490
& 0.3088
& 0.3422
& 0.7594
& 6.4746
& 8.3230
& 0.8049
& 0.7790
& 0.7035 \\

& \smallmethod{FairGroup}
& 0.2796
& 0.3111
& \textbf{0.3823}
& 0.3067
& 0.6522
& 6.4378
& 8.4415
& 0.7933
& 0.6950
& \textbf{0.5786} \\

& \smallmethod{SuppGroup}
& 0.2680
& 0.3647
& 0.3059
& 0.3294
& 0.7310
& 6.8686
& 8.6710
& 0.7126
& 0.7443
& 0.6723 \\

& \smallmethod{\makecell[l]{SuppGroup\\+Creator}}
& \textbf{0.3037}
& \textbf{0.4118}
& 0.3186
& \textbf{0.2696}
& \textbf{0.6324}
& \textbf{5.7783}
& \textbf{7.3543}
& \textbf{0.6942}
& \textbf{0.6816}
& 0.6302 \\

\makecell{SmolLM2-360M\\Instruct}
& \smallmethod{NTP}
& 0.2188
& 0.0392
& 0.3039
& 0.6569
& 0.5889
& 7.3547
& 9.1012
& 0.4331
& 0.6363
& 0.9217 \\

& \smallmethod{FairGroup}
& 0.2464
& 0.0588
& 0.2745
& 0.6667
& \textbf{0.5608}
& 7.1446
& 9.2352
& 0.1639
& 0.5961
& 0.8768 \\

& \smallmethod{SuppGroup}
& 0.2285
& 0.0882
& 0.3235
& 0.5882
& 0.7928
& 6.6818
& 8.5929
& 0.1691
& 0.5901
& 0.9007 \\

& \smallmethod{\makecell[l]{SuppGroup\\+Creator}}
& \textbf{0.2767}
& \textbf{0.2176}
& \textbf{0.3353}
& \textbf{0.4471}
& 0.5889
& \textbf{6.4737}
& \textbf{8.5414}
& \textbf{0.1092}
& \textbf{0.4195}
& \textbf{0.5610} \\

\end{tblr}
\caption{Comparison of NTP and exposure-aware objectives across model families on Kaito. Best available values within each model block are highlighted in bold.}
\label{tab:model_fairness_results}
\end{table*}

Table~\ref{tab:appendix-ranking-skill} reports
additional ranking effectiveness and skill coverage
results at cutoffs 5 and 10 on Kaito.

\begin{table*}[t]
\centering
\small
\setlength{\tabcolsep}{4pt}
\renewcommand{\arraystretch}{1.08}

\resizebox{\textwidth}{!}{%
\begin{tabular}{llcccccc}
\toprule
Model & Method
& P@5
& P@10
& R@5
& R@10
& SkillCov@5
& SkillCov@10 \\
\midrule

\multirow{4}{*}{Llama-3.2-1B}
& NTP
& 0.9529 & 0.4941
& 0.1209 & 0.1260
& 0.8824 & 0.8824 \\

& FairGroup
& 0.9529 & 0.5706
& 0.1213 & 0.1414
& 0.8578 & 0.8775 \\

& SuppGroup
& \textbf{0.9765} & 0.5765
& \textbf{0.1236} & 0.1419
& 0.8775 & 0.9167 \\

& SuppGroup+Creator
& 0.9529 & \textbf{0.6882}
& 0.1208 & \textbf{0.1637}
& \textbf{0.9314} & \textbf{0.9314} \\

\midrule

\multirow{4}{*}{Llama-3.2-3B}
& NTP
& 0.7765 & 0.5024
& 0.0972 & 0.1267
& 0.9020 & 0.9422 \\

& FairGroup
& 0.9059 & 0.5165
& 0.1143 & 0.1314
& 0.8186 & 0.8765 \\

& SuppGroup
& 0.9882 & \textbf{0.6588}
& 0.1264 & \textbf{0.1676}
& \textbf{0.9265} & \textbf{0.9637} \\

& SuppGroup+Creator
& \textbf{1.0000} & 0.5765
& \textbf{0.1281} & 0.1477
& 0.9118 & 0.9559 \\

\midrule

\multirow{4}{*}{Llama-3.1-8B}
& NTP
& 0.8353 & 0.5529
& 0.1121 & 0.1491
& 0.8333 & 0.8333 \\

& FairGroup
& 0.8471 & 0.5765
& 0.1077 & 0.1406
& 0.8235 & 0.8725 \\

& SuppGroup
& 0.8588 & 0.6000
& 0.1061 & 0.1428
& 0.8382 & 0.8382 \\

& SuppGroup+Creator
& \textbf{0.9412} & \textbf{0.6941}
& \textbf{0.1205} & \textbf{0.1694}
& \textbf{0.8431} & \textbf{0.8922} \\

\midrule

\multirow{4}{*}{\makecell{DeepSeek-R1-Distill\\Qwen-1.5B}}
& NTP
& 0.9176 & 0.5294
& 0.1147 & 0.1324
& 0.8333 & 0.8529 \\

& FairGroup
& \textbf{0.9765} & 0.5000
& \textbf{0.1257} & 0.1281
& \textbf{0.9412} & \textbf{0.9412} \\

& SuppGroup
& 0.9059 & 0.4706
& 0.1132 & 0.1157
& 0.8039 & 0.8039 \\

& SuppGroup+Creator
& 0.9529 & \textbf{0.5882}
& 0.1210 & \textbf{0.1455}
& 0.8824 & 0.8824 \\

\midrule

\multirow{4}{*}{Qwen2.5-7B}
& NTP
& \textbf{0.7176} & 0.4400
& 0.0908 & \textbf{0.1119}
& 0.7402 & 0.8029 \\

& FairGroup
& 0.6353 & 0.3929
& 0.0805 & 0.1007
& 0.6912 & 0.7647 \\

& SuppGroup
& 0.6941 & \textbf{0.4612}
& 0.0820 & 0.1110
& \textbf{0.9118} & \textbf{0.9431} \\

& SuppGroup+Creator
& \textbf{0.7176} & 0.4047
& \textbf{0.0917} & 0.1031
& 0.8676 & 0.9049 \\

\midrule

\multirow{4}{*}{SmolLM2-360M}
& NTP
& 0.5294 & 0.3471
& 0.0660 & 0.0872
& 0.6176 & 0.6725 \\

& FairGroup
& 0.4965 & 0.2929
& 0.0621 & 0.0732
& 0.6078 & 0.6794 \\

& SuppGroup
& 0.5059 & 0.3000
& 0.0645 & 0.0770
& 0.6275 & 0.6873 \\

& SuppGroup+Creator
& \textbf{0.6000} & \textbf{0.3835}
& \textbf{0.0768} & \textbf{0.0982}
& \textbf{0.6765} & \textbf{0.7461} \\

\bottomrule
\end{tabular}
}
\caption{Ranking and skill coverage results on Kaito at cutoffs 5 and 10.}
\label{tab:appendix-ranking-skill}
\end{table*}

\end{document}